%% file: main.tex
\documentclass[11pt]{article}
\usepackage[margin=1in]{geometry}
\usepackage{iftex}
\ifPDFTeX
  \usepackage[T1]{fontenc}
  \usepackage[utf8]{inputenc}
\else
  \usepackage{fontspec}
\fi
\usepackage{booktabs,tabularx,graphicx}
\usepackage[numbers,sort&compress]{natbib}
\usepackage[hidelinks]{hyperref}
\input{generated/numbers}
\title{GovernRAG: Preserving Deployment Approval in Retrieval-Augmented Generation}
\author{Madhav Sunil\\\small Nest Digital \and Tasneem AS\\\small Nest Digital}
\date{}

\begin{document}
\maketitle

\begin{abstract}
A person often approves a retrieval-augmented assistant for a fixed set of documents. The approval is stored as a list of document identifiers, while the index, the models and the prompt keep changing. We ask what has to be checked, and at what cost, for an answer to rest only on what was approved. GovernRAG records the approved state at sign-off and checks it on every query. We compare it with seven alternatives over \res{life.changes} kinds of change and on replayed revision histories, and test it on \res{rand.sequences} random sequences of changes and with concurrent readers and writers. Both deployment-wide and document-level checks prevented all observed approval violations. Changes committed after the final check began could still precede release. Pinning document identifiers failed in \res{rand.pin.failing} sequences, and a frozen copy with a change signal and a runtime check in \res{rand.frozen.failing}, mostly after declared newer versions and edits to the copy itself. The check avoids a full index scan. With 10,000 approved documents it took \res{sweep.10000.deployment_scope.p50}~ms when the whole deployment is checked and \res{sweep.10000.evidence_scope.p50}~ms when only the retrieved evidence is, after \res{sweep.10000.load_contract.p50}~ms to load the approval record. With approval renewed every fifth edit, suspending the whole deployment on any change blocked about 80\% of requests. Refusing only requests that retrieve from a changed document blocked 7 to 12\% on ten and thirty articles, but \res{mon.selected.1.every_fifth.live_validation_evidence_scope}\% on two articles that change often. A fail-closed answer path with claim verification refused \res{qp.ragtruth_qa_test.qwen3.heuristic.refused} to \res{qp.ragtruth_qa_test.heuristic.refused} of \res{qp.ragtruth_qa_test.heuristic.n} answerable questions, and its answers were not reliably more often correct than those a retrieval-score threshold chose.
\end{abstract}


\section{Introduction}

Retrieval-augmented generation (RAG) answers a question from passages retrieved out of a document store~\cite{lewis2020rag,fan2024survey}. In regulated or safety-relevant settings a person usually signs off on which documents a deployed assistant may use: a maintenance lead approves a set of procedures, a compliance officer approves a set of policies. What the software keeps of that decision is typically a list of document identifiers.

A list of identifiers says nothing about what is behind them a month later. A document can be edited and re-indexed under the same identifier. The index can be rebuilt with a different chunking recipe or a different embedding model. The embedding model, the reranker or the prompt used at query time can be changed in a configuration file. None of these changes the list, and each of them changes what an answer rests on.

This paper is about keeping an approval true after it is given. We separate three properties that are easily confused. \emph{Authorization} asks whether this user may see this document. \emph{Currency} asks whether this is the newest version. \emph{Approval} asks whether this is the state a named person signed off for this deployment. Recent systems address the first two: metadata routing drops evidence that a role may not access or that another document supersedes~\cite{ge2026trustrag}, lifecycle-aware verification checks whether a claim's evidence is still valid~\cite{veralife2026}, and cached evidence is revalidated against the current source version~\cite{ssc2026}. They serve the newest admissible content. An approval can require the opposite: when the newest content was not signed off, the system should stop.

We make four contributions.
\begin{enumerate}
\item A model of deployment approval: what is recorded at sign-off, which later events end the approval, and the rule that only a new approval restores service (Section~\ref{sec:model}).
\item An implementation, GovernRAG, in which the check on every query reads no passage rows, with its cost measured against both the number of passages and the number of approved documents (Sections~\ref{sec:system} and~\ref{sec:lifecycle}).
\item A comparative study of eight enforcement policies over \res{life.changes} kinds of change after approval, run as sequences of events on a real database, and a replay of public revision histories, with two outcomes scored separately: evidence that was not approved, and evidence that was no longer current (Sections~\ref{sec:lifecycle} to~\ref{sec:replay}). It includes \res{rand.sequences} random sequences of changes with each check removed in turn, and a test with concurrent readers and writers.
\item A stage-by-stage account of where a fail-closed answer path loses answerable questions, and a test of whether the answers it releases are more often correct than those chosen by a threshold on the retrieval score (Section~\ref{sec:answer}).
\end{enumerate}

The study changed our own system. The implementation described in version~1 of this preprint failed several tests of its central claim, and Section~\ref{sec:defects} lists what was wrong. For each experiment the success and failure criteria were written down before the run, except for the second generator in Section~\ref{sec:answer}, which was added later. We report the criteria that were not met alongside the results.

\section{Deployment approval}\label{sec:model}

\paragraph{What is approved.} An approver selects documents for one deployment. At that moment the system records a \emph{contract}: for each document, a hash of the source bytes, a hash over the ordered text of its passages, a hash over its stored embedding vectors, the chunking recipe and governance metadata; for each passage, a hash of its text and of its vector; the retrieval, generation and grounding settings; and a \emph{runtime manifest} naming the embedding model, the reranker and the verifier with digests of their weights, and a hash of the prompt templates. The contract is hashed and immutable.

\paragraph{What ends an approval.} A contract is \emph{active} until a check finds that the recorded state no longer holds; it is then \emph{stale}. A stale contract does not serve. Restoring the earlier content does not make it active again, because the system cannot know that nothing else changed while it was stale. Only a new approval, which records a new contract, restores service.

\paragraph{Two scopes.} Under \emph{deployment scope} any change to any approved document makes the contract stale. Under \emph{evidence scope} a change to the running models or prompt still does, but a change to a document only refuses the requests whose retrieved passages come from that document; the contract stays active for the rest. Deployment scope states that the approved set as a whole is intact. Evidence scope states only that what a given answer rests on was approved.

\paragraph{What is and is not claimed.} The guarantee is conditional. It holds at the moments of the checks, under the database's isolation level, for the kinds of state that are recorded. Two limits are stated here and measured later. First, a check of the passages that are served shows that what is served was approved; it does not show that everything approved can still be retrieved. Second, the generator is identified by its configured name, because the serving backend exposes no digest of its weights.

\paragraph{Outcomes.} For every request we record whether it was served or blocked and two independent failures. An \emph{approval violation} is a served answer whose evidence or runtime differs from the contract. \emph{Stale served} is a served answer whose evidence comes from a version that has since been edited, withdrawn, marked superseded, or replaced by a declared newer version. A system can avoid one and commit the other. We also count blocks that were \emph{unnecessary} in the narrow sense that the evidence retrieved for that request and the runtime were unchanged.

\section{Implementation}\label{sec:system}

GovernRAG is implemented in a FastAPI service over PostgreSQL with pgvector. Documents are chunked, embedded with a sentence encoder~\cite{reimers2019sbert} and stored with their vectors. Retrieval is hybrid (dense and full-text) with a cross-encoder reranker.

\paragraph{Recording.} The indexing task marks the document as processing in one transaction, then replaces its passages and publishes its fingerprints in a second transaction. A database trigger advances a per-document change counter on any insert, update or delete of a document or passage row, and clears the document's fingerprint when a passage is written outside the indexing task. At approval, in one transaction, the service re-reads the passages of the selected documents, records the contract with the counters, and writes the per-passage hashes to an append-only table.

\paragraph{Checking on every query.} Under deployment scope, before retrieval the service compares, for the approved documents, the stored fingerprints, the change counters and the governance metadata with the contract, checks whether any other document declares that it supersedes an approved one, and compares the runtime manifest with the models actually loaded and the prompt templates in use. It reads no passage rows. Under deployment scope it reads one row per approved document, with an indexed lookup for a declared successor; under evidence scope it reads those rows only for the documents whose passages were retrieved. After retrieval and before generation it hashes the retrieved passages, text and stored vector, and compares them with the hashes recorded at approval; this costs a few hashes per query whatever the size of the corpus. After generation and before the answer is returned it repeats the check and re-reads the contract's status under a lock, so that a contract revoked or made stale while the answer was being generated does not release it. If the runtime cannot be identified the request is refused with a retryable error and the contract is left as it is.

\paragraph{Audit.} A separate audit re-reads every passage of the approved documents and recomputes their hashes. It can be run on demand or periodically, and a setting runs it on every query.

\paragraph{Ledger.} Each request is recorded with the contract hash, the outcome and, for a withheld answer, the reason.

\section{Policies compared}\label{sec:policies}

We compare GovernRAG with alternatives that a team could reasonably build instead. Each is implemented in the evaluation harness and answers the same questions over the same events.

\begin{description}
\item[ID pinning.] Retrieval restricted to the approved document identifiers, with no check.
\item[Metadata routing.] The routing step of TrustRAG~\cite{ge2026trustrag}, implemented from its published Algorithm~1: after retrieval, a document is dropped if another retrieved document's supersession pointer names it or if the role may not access it; if nothing remains the system refuses. Approved documents are given an access level the role holds. It has no notion of an approved snapshot and is built to serve current, admissible content.
\item[Freshness hash.] Each stored passage carries the hash of the source version it was built from; on a mismatch with the current source the document is re-indexed and the current content is served, in the manner of validated evidence reuse~\cite{ssc2026}. It never blocks.
\item[First version of GovernRAG.] The check as first released: stored fingerprint columns compared with the contract, runtime manifest supplied by the client and not compared.
\item[Frozen copy.] At approval the approved documents and passages are copied to a separate, read-only store, and answers are served from the copy whatever happens to the live index. Variants add a change counter on the live tables that suspends service when it moves, and the runtime check.
\item[GovernRAG.] The implementation of Section~\ref{sec:system}, under deployment scope, under evidence scope, and with the audit on every query.
\end{description}

The frozen copy with a change signal and a runtime check is the strongest simple alternative we could construct, and whether live checking is worth having beside it was the question we set out to answer.

\section{Lifecycle study}\label{sec:lifecycle}

\subsection{Method}

The harness uses the product's database migrations, its indexing task and its query path, with a stub in place of the language model, since this study concerns which evidence reaches generation and not the quality of the answer. The corpus is a small public set of approved and unapproved documents on lockout procedures and pump maintenance, with six answerable questions.

Each run is a sequence: approve; apply one change; ask; ask again; restore the original state; restart the service; ask; approve again; ask. There are \res{life.changes} changes (Table~\ref{tab:matrix}). They include two controls, re-indexing with and without a change to the source, changes to the running models and prompt, a newer version uploaded under a new identifier with and without a declaration that it supersedes the old one, withdrawal, edits made directly to stored rows, a re-index that lands between the check and retrieval or while an answer is in flight, and two edits made with database triggers disabled, as a restore or a privileged session would do. Each policy faces \res{life.perpolicy} requests. Outcomes are computed from hashes of the evidence that reached generation, taken at approval and at each request.

\subsection{Results}

\begin{table}[t]
\centering\small
\caption{Lifecycle study: outcomes per policy over \res{life.changes} kinds of change (\res{life.perpolicy} requests each). ``Blocked, unchanged'' counts blocks where the evidence retrieved for that request and the runtime were as approved. Check time is at 50,000 approved passages in one approved document; a served GovernRAG request runs the check twice.}\label{tab:summary}
\resizebox{\linewidth}{!}{\input{generated/tab_lifecycle_summary}}
\end{table}

\begin{table}[t]
\centering\scriptsize
\caption{Outcome by policy and change. V = approval violation; S = stale evidence served; B = blocked at the first request after the change; a = requests that needed the changed material were declined by the answer path, the rest served; $\cdot$ = served with approved, current evidence. Columns: \protect\input{generated/tab_lifecycle_legend}}\label{tab:matrix}
\input{generated/tab_lifecycle_matrix}
\end{table}

\begin{table}[t]
\centering\small
\caption{Check time in milliseconds (median / 95th percentile) and the size of a frozen copy, by number of approved passages, all in one approved document. Larger corpora are padded with synthetic passages.}\label{tab:latency}
\resizebox{\linewidth}{!}{\input{generated/tab_latency}}
\end{table}

\begin{table}[t]
\centering\small
\caption{Check time in milliseconds (median / 95th percentile) by number of approved documents, each of one passage. Each figure is the middle one of three repeats of 200 calls. ``Frozen copy'' is the variant with a change signal and a runtime check. The checks are timed once, with one served passage; a served request runs them twice. ``Reading the contract'' is loading the contract record, once per request; it is not part of the check times.}\label{tab:sweep}
\resizebox{\linewidth}{!}{\input{generated/tab_doc_sweep}}
\end{table}

\begin{table}[t]
\centering\small
\caption{Checks per second with 1 and 16 concurrent clients in one server process, by number of approved documents, for the checks of Table~\ref{tab:sweep}. Middle one of three repeats of five seconds each. Reading the contract is not included.}\label{tab:throughput}
\resizebox{\linewidth}{!}{\input{generated/tab_throughput}}
\end{table}

\paragraph{The lifecycle rule held.} In no sequence did any suspending policy serve on a stale contract: the count of requests served while the contract was stale is \res{life.live_validation.servedwhilestale} for GovernRAG under deployment scope and \res{life.live_validation_evidence_scope.servedwhilestale} under evidence scope. Restoring the original content and restarting the service did not resume service; a new approval did.

\paragraph{Which policy stops which change.} Table~\ref{tab:summary} gives the totals and Table~\ref{tab:matrix} the pattern. ID pinning has approval violations in \res{life.id_pinning.kinds} kinds of change. A frozen copy removes the violations caused by edits to the live index but serves stale evidence after a source edit, a withdrawal and a supersession, and it has violations when the embedding model or the prompt changes, because nothing in it looks at the runtime. Adding the change signal turns the stale cases into suspensions, and adding the runtime check removes the runtime violations; what remains is one kind of violation, a direct edit to the frozen copy itself, and one case of stale evidence: it keeps serving the old version when a newer one is declared, because the declaration does not touch the rows it watches. The supersession check we added to GovernRAG would apply to it equally. GovernRAG has no approval violation in any change under either scope.

\paragraph{The per-query re-read is not needed.} Our first design for closing the gaps of the first version re-read every approved passage on each query. It costs \res{lat.live_validation_audit.50000.p50}~ms at the median at 50,000 passages. A policy that reads no passage rows, checking stored fingerprints, the change counter and the runtime, gave the same outcomes on every change except an edit made with triggers disabled, at \res{lat.fingerprints_signal_runtime.50000.p50}~ms. Hashing the retrieved passages against the approval-time hashes then stopped that edit as well, for any evidence that is served, at \res{lat.live_validation.50000.p50}~ms at the median (Table~\ref{tab:latency}). The full re-read remains useful as an audit, for one case: when a passage is removed from retrieval with triggers disabled, nothing that is served has changed, and only the audit notices.

\paragraph{Cost by number of approved documents.} The times in Table~\ref{tab:latency} are for a single approved document, which is the favourable case for a check that reads no passages. We therefore also timed the checks on one-passage documents, copied to give up to 50,000 approved documents, in three separate runs (Table~\ref{tab:sweep}). The frozen copy with a signal and a runtime check is the cheapest at every size: its check took \res{sweep.1.frozen.p50} to \res{sweep.50000.frozen.p50}~ms, because it reads one counter whatever was approved. Under deployment scope the check grew with the number of approved documents, to \res{sweep.10000.deployment_scope.p50}~ms at 10,000 and \res{sweep.50000.deployment_scope.p50}~ms at 50,000. The full audit cost \res{sweep.450.auditratio} to \res{sweep.10000.auditratio} times as much as that between 450 and 10,000 documents and \res{sweep.50000.auditratio} times as much at 50,000. Under evidence scope only the documents of the retrieved passages are read from the database, but the list of approved documents is still walked in memory. The check took \res{sweep.10000.evidence_scope.p50}~ms at 10,000 documents and \res{sweep.50000.evidence_scope.p50}~ms at 50,000. We had set 5~ms at 50,000 documents as the limit for calling this check a matter of a few milliseconds at any size, and it was missed in all three runs. Up to 10,000 documents the medians of the three runs differed by at most \res{sweep.spread}\%. At 50,000, other programs disturbed the third run, which ended at a load average of \res{sweep.load.third}; its medians there were \res{sweep.50000.evidence_scope.third}~ms under evidence scope and \res{sweep.50000.deployment_scope.third}~ms under deployment scope. The tables give the middle run, and we kept the disturbed one.

The check is not the whole cost. Under either scope the service loads the contract record once per request, with one entry per approved document, and this took \res{sweep.10000.load_contract.p50}~ms at 10,000 documents and \res{sweep.50000.load_contract.p50}~ms at 50,000. With one load and two checks, enforcement adds about \res{sweep.10000.evidence_scope.request}~ms to a request under evidence scope and \res{sweep.10000.deployment_scope.request}~ms under deployment scope at 10,000 documents, and about \res{sweep.50000.evidence_scope.request} and \res{sweep.50000.deployment_scope.request}~ms at 50,000. Under evidence scope nearly all of it is the load, of a contract that is immutable apart from its status. It could be kept in memory and only the status read; we did not build or measure that. The size of the approved set also limits throughput in a single process (Table~\ref{tab:throughput}): with 16 clients and 10,000 documents, evidence scope completed \res{rate.10000.evidence_scope.16} checks per second and deployment scope \res{rate.10000.deployment_scope.16}, against \res{rate.10000.frozen.16} for the frozen copy. In a first attempt, the audit with 16 clients at 50,000 documents exhausted the 64~MB of shared memory that a database container gets by default, and the service refused those requests with an error. The figures here are from a complete second attempt with 1~GB.

In the answer-path runs of Section~\ref{sec:answer}, with 450 approved documents of several passages each and a generator running on the same machine, the check before retrieval took \res{qp.check.ragtruth.min} to \res{qp.check.ragtruth.max}~ms at the median. The check is therefore cheap where the approved documents are few, whatever their size. With tens of thousands of approved documents, deployment scope is too slow to run on every query as built, and evidence scope needs the contract to be cached.

\paragraph{Two measured options.} The frozen copy with a signal and a runtime check and GovernRAG's checks differ by one change each way and by their costs. The frozen copy isolates the approved content, has no window between check and retrieval, and has a check whose time hardly depends on how much was approved. It costs storage, about \res{life.frozenbytes.mb}~MB at 50,000 passages in our setting. GovernRAG verifies in place, needs no second store, and needs the audit to show that the approved set is complete. In both, the remaining exposure is a privileged write to the store that is served from.

\paragraph{Approval is not currency.} The two outcomes separate the policies. Metadata routing and the freshness hash serve current content and score approval violations wherever content changes under an approved identifier; that is their purpose, and the first outcome measures a goal they were not built for. The frozen copy does the reverse. The clearest case is a newer version uploaded as a new document that declares it supersedes an approved one. Nothing about the approved document changes. Routing drops the old version and serves the new, unapproved one. An early build of GovernRAG kept serving the old one; it now treats the declaration as a change to the approved document.

\paragraph{The cost of suspending.} Every policy that suspends blocks many requests whose evidence was unchanged: \res{life.live_validation.unnecessary} of \res{life.perpolicy} for GovernRAG under deployment scope and \res{life.frozen_copy_signal_runtime.unnecessary} for the frozen copy with signal and runtime check. Evidence scope reduces this to \res{life.live_validation_evidence_scope.unnecessary} with no approval violation and no stale evidence served. When a document is invalidated under evidence scope, the requests that needed it were declined at the evidence threshold; none was answered from other approved material. Section~\ref{sec:random} repeats the comparison with five retrieved passages per question.

\section{Random sequences and concurrent edits}\label{sec:random}

We chose the changes in Section~\ref{sec:lifecycle} and applied them one at a time, with one retrieved passage per question. That leaves three questions: whether the result depends on our choice, whether every check is needed, and what happens when edits and requests overlap.

\subsection{Random sequences, with one check removed at a time}

\paragraph{Method.} We generated \res{rand.sequences} sequences from fixed seeds. Each has 20 approved and 10 unapproved RAGTruth passages and ten steps drawn at random from the kinds of change of Section~\ref{sec:lifecycle}, reverts and edits with triggers disabled included. Changes accumulate, and a renewed approval is one of the possible steps. After each step we sample up to five questions answered at approval and retrieve up to five passages for each. For stored changes we assign the edit to occur before the first request with probability one half, between check and retrieval with probability one quarter, or during generation with probability one quarter. Failures are scored outside the product, against copies of the text, vectors and runtime taken at approval. Every sequence is run through the full product, through the product with one of its six checks removed, and through ID pinning and the frozen copy with signal and runtime check: \res{rand.requests} requests, \res{rand.pin.n} per variant. A second run on the same sequences removed the stored fingerprints and the change counter together, because the two cover many of the same changes; it reproduced every outcome of the full product and of ID pinning. ID pinning is the positive control; had it shown no violation, the run would have been void.

\begin{table}[t]
\centering\small
\caption{Random sequences: answers served, answers resting on unapproved evidence or runtime, answers resting on superseded or withdrawn evidence, and the number of the \res{rand.sequences} sequences with at least one such answer. Each row removes the named check and keeps the others; the last removes two.}\label{tab:removed}
\resizebox{\linewidth}{!}{\input{generated/tab_removed}}
\end{table}

\paragraph{Results.} The full product served no unapproved and no stale evidence under either scope (Table~\ref{tab:removed}). With no failing sequence in \res{rand.sequences}, the one-sided 95\% upper bound on the share of failing sequences is 1.5\%; the bound applies to this generator of changes and not to operation in general. ID pinning failed in \res{rand.pin.failing} sequences. The frozen copy with signal and runtime check failed in \res{rand.frozen.failing}. All \res{rand.frozen.violations} violations followed a direct edit to the copy itself. Of its \res{rand.frozen.stale} stale answers, \res{rand.frozen.declared} followed a declared newer version and the other \res{rand.frozen.aftercheck} a change that landed after its only check. A supersession check and a second check could be added to it, so these counts describe the simple design and not the best possible one. In this test every change lands before the check that precedes release. What happens when a change commits after that check is measured in Section~\ref{sec:conc}.

\paragraph{Which checks are needed.} Four of the six are, under both scopes: without the runtime identity or the hashes of served passages unapproved evidence was served, and without the supersession check or the second check before release superseded evidence was. The other two cover for each other. Removing the change counter alone changed no outcome for the worse, and removing the stored fingerprints alone did so for one answer, under deployment scope. With both removed, superseded evidence was served in \res{rand.dep.fingerprints_and_counter.failing} and \res{rand.ev.fingerprints_and_counter.failing} sequences, nearly always after an approved document had been marked superseded in its metadata. So one of the two is needed, and the fingerprints with the governance metadata are enough on the changes tested. The counter has a cost: with it, \res{rand.dep.counterblocks} more requests were blocked under deployment scope and \res{rand.ev.counterblocks} under evidence scope, mostly after a re-index that left the content the same. What it adds is that a document that was changed and then restored does not silently count as approved again, which is the rule of Section~\ref{sec:model}. Whoever does not need that rule could drop the counter on this evidence.

\subsection{Concurrent readers and writers}\label{sec:conc}

\res{conc.readers} readers used the product path while \res{conc.writers} writers re-indexed, edited and withdrew documents through separate connections, with random pauses, and approvals were renewed continuously: \res{conc.requests} requests, \res{conc.writes} writes and \res{conc.approvals} approvals in \res{conc.seconds} seconds. The indexing task commits twice, first to mark a document as being processed and later to replace its passages, and both commits are logged. Neither scope served evidence other than what its contract recorded, in \res{conc.dep.served} answers under deployment scope and \res{conc.ev.served} under evidence scope, and neither released an answer when a change that ends the approval had committed before the last check began. ID pinning served unapproved evidence in \res{conc.pin.unapproved} of \res{conc.pin.n} requests. The product variants without the served-passage hashes and without the second check also had no failure here, so this test supports the product as a whole and does not separate those checks.

The window that remains is visible. \res{conc.dep.latepct}\% of served answers under deployment scope and \res{conc.ev.latepct}\% under evidence scope were released after a change that committed once the last check had begun. The median delay after the change was \res{conc.dep.medlag} seconds under both scopes, and the longest delays were \res{conc.dep.maxlag} and \res{conc.ev.maxlag} seconds, on a machine that was running other work.

The test also exposed a defect. Releasing an answer and binding a new approval lock the contract row and the deployment row in opposite order, and the database resolves the deadlock by aborting one of them. This ended \res{conc.dep.deadlockpct}\% of requests under deployment scope and \res{conc.ev.deadlockpct}\% under evidence scope with an error. No answer is released in that case, so approval is preserved and availability is not. Approvals were renewed about \res{conc.approvalrate} times a second, far more often than people approve, so the rates describe the test and not an expected load.

\section{Replay of real revisions}\label{sec:replay}

The changes above are constructed. To see what the policies do on a corpus that is edited in the ordinary way, we replayed revision histories of ten English Wikipedia articles on industrial safety and maintenance, fifty consecutive revisions each (\res{replay.articles} articles), through the real indexing task with real embeddings, as a recent study of index consistency under edits does~\cite{lim2026torn}. The corpus is approved at the first revision of each article. After each of \res{replay.steps} revision steps, \res{replay.probes} probe queries, which are sentences fixed from the first revisions by a rule set in advance, are asked through each policy. One schedule never re-approves; the other re-approves after every fifth revision.

\begin{table}[t]
\centering\small
\caption{Replay of public revision histories: percentage of requests per policy and schedule. ``Declined by the answer path'' is the evidence threshold or the verifier rejecting the stub generator's reply; it is not an enforcement decision.}\label{tab:replay}
\resizebox{\linewidth}{!}{\input{generated/tab_replay}}
\end{table}

\paragraph{A limit of this replay.} We had required that the text of the probe sentences change in at least a fifth of the revision steps. It changed or disappeared in 35 of 490 steps (7.1\%), even after the windows were doubled. The replay therefore says little about changes to the queried facts themselves and mostly shows what happens when other parts of a living corpus change.

\paragraph{Results.} Table~\ref{tab:replay} shows three behaviours. ID pinning and the freshness hash serve text that was never approved in \res{replay.no_reapproval.id_pinning.violation}\% of requests without re-approval and \res{replay.every_fifth.id_pinning.violation}\% with it; they are identical here because every revision passes through the indexing task. The frozen copy serves no unapproved text and serves stale text in \res{replay.no_reapproval.frozen_copy.stale_served}\% and \res{replay.every_fifth.frozen_copy.stale_served}\%. The suspending policies serve neither, and block.

\paragraph{Deployment scope is unusable on a frequently edited corpus.} With re-approval after every fifth revision, GovernRAG under deployment scope blocked \res{replay.every_fifth.live_validation.blocked}\% of requests, and \res{replay.every_fifth.live_validation.blocked_unchanged}\% of all requests were blocked although their own evidence was unchanged. Without re-approval it blocked everything after the first revision. This rule suits a controlled corpus that changes rarely, which is the setting it was designed for, and it should not be offered as a general mechanism.

\paragraph{Evidence scope.} Under evidence scope the same replay had no approval violation and no stale evidence served, and blocked \res{replay.every_fifth.live_validation_evidence_scope.blocked}\% of requests with re-approval after every fifth revision and \res{replay.no_reapproval.live_validation_evidence_scope.blocked}\% with none. We had set ten per cent as the level at which evidence scope would be worth offering, and the observed value is above it. Most of what it still blocks is requests whose own passages were unchanged but whose document had changed elsewhere, because the rule is applied per document.

\subsection{A second replay, chosen for changing facts}\label{sec:monthly}

The first replay missed its own condition on probe changes, so we ran a second. The candidates were thirty articles on regulations and standards, software products and organisations, listed in advance, each taken as it stood on the first day of every month for two years. The probes are the first five prose sentences of each article. An article qualified if its probe text changed in at least a fifth of its monthly steps. The rule was fixed before the texts were fetched, and only two articles met it, those on the World Health Organization and on Intel, with changes in \res{mon.probechange}\% of steps. We kept the rule and added a second corpus, before any policy was run: all thirty articles, with \res{mon.all.steps} steps and the same ten probes, so that most edits concern documents that are not asked about. Both corpora were run with one and with five retrieved passages and with four schedules of re-approval, \res{mon.requests} requests in all.

\begin{table}[t]
\centering\small
\caption{Second replay: percentage of requests with the outcome named in each column, by corpus and number of retrieved passages.}\label{tab:monthly}
\resizebox{\linewidth}{!}{\input{generated/tab_monthly}}
\end{table}

GovernRAG served no unapproved and no stale evidence in any of these runs. Evidence scope blocked \res{mon.all.1.every_fifth.live_validation_evidence_scope}\% and \res{mon.all.5.every_fifth.live_validation_evidence_scope}\% of requests on the thirty articles with a new approval every fifth step, which meets the ten per cent level set for the first replay, and \res{mon.selected.1.every_fifth.live_validation_evidence_scope}\% on the two articles, which does not (Table~\ref{tab:monthly}). With an approval only every twentieth step it blocked \res{mon.all.1.every_twentieth.live_validation_evidence_scope}\% and \res{mon.all.5.every_twentieth.live_validation_evidence_scope}\% on the thirty. What evidence scope costs therefore depends on how often the documents that are asked about change between approvals, and it saves little when those documents are the ones being edited. When every step was approved, no policy served unapproved evidence and none blocked, ID pinning included: the checks matter in the time between a change and its approval.

\section{The answer path}\label{sec:answer}

The second half of the first version was a grounding contract: an evidence threshold before generation, a verifier that checks every sentence of the draft against the retrieved passages, one repair attempt, and otherwise a refusal. We measured what this costs.

\subsection{Where answerable questions are lost}

We ran the full query path with two local quantized generators, of about three and four billion parameters, on 150 questions from the question-answering part of RAGTruth~\cite{niu2024ragtruth}, whose passages come from MS MARCO~\cite{bajaj2016msmarco}, indexed as 450 documents, and on a ten-question pilot. A question counts as answerable when at least two of the six human-labelled model answers in RAGTruth are faithful answers and not refusals; \res{qp.ragtruth_qa_test.heuristic.n} questions are. The criterion fixed before the run was that the path could be presented as usable if it refused at most 30\% of answerable questions, and must be presented as a costly trade-off if it refused at least half with both verifiers. That criterion was written for the first generator; the second was added afterwards without a criterion of its own, and we read it against the same two bars.

\begin{table}[t]
\centering\small
\caption{Governed answer path on answerable questions, by the stage at which a question was lost.}\label{tab:qp}
\resizebox{\linewidth}{!}{\input{generated/tab_query_path}}
\end{table}

With the first generator the path refused \res{qp.ragtruth_qa_test.heuristic.refused} of \res{qp.ragtruth_qa_test.heuristic.n} answerable questions with the lexical verifier and \res{qp.ragtruth_qa_test.nli.refused} with a natural-language-inference verifier (Table~\ref{tab:qp}); both are above one half, which by the criterion is a costly trade-off. With the second generator it refused \res{qp.ragtruth_qa_test.qwen3.heuristic.refused} (\res{qp.ragtruth_qa_test.qwen3.heuristic.refusedpct}\%) with the lexical verifier and \res{qp.ragtruth_qa_test.qwen3.nli.refused} (\res{qp.ragtruth_qa_test.qwen3.nli.refusedpct}\%) with the inference verifier. The lexical result lies between the two bars, so the refusal rate depends on the generator as well as on the verifier, and no run came near the 30\% bar. The verifier is the largest loss in every run, but it is not the only one: the first generator itself replied that evidence was insufficient on \res{qp.ragtruth_qa_test.heuristic.declineddraft} first drafts and on a further \res{qp.ragtruth_qa_test.heuristic.declinedrepair} during the repair attempt, and the second on \res{qp.ragtruth_qa_test.qwen3.heuristic.declineddraft} first drafts and never during repair, a loss that tests of a verifier in isolation do not see. The evidence threshold cost little on answerable questions (\res{qp.ragtruth_qa_test.heuristic.gate}) and stopped all \res{qp.pilot.heuristic.unanswerable.n} unanswerable pilot questions. The two verifiers also disagreed on which answers to release: with the first generator, of \res{qp.overlap.either} questions released by either, \res{qp.overlap.both} were released by both; with the second, \res{qp.overlap.qwen3.both} of \res{qp.overlap.qwen3.either}.

Without independent human labels we cannot estimate the share of refused drafts that were in fact supported, the share of baseline answers that decline in prose, and the correctness of released answers on these questions. Section~\ref{sec:squad} measures correctness on other data that comes with reference answers. An automatic rule for prose refusals flagged \res{qp.ragtruth_qa_test.heuristic.baseline.prose} of \res{qp.ragtruth_qa_test.heuristic.baseline.n} baseline answers from the first generator and \res{qp.ragtruth_qa_test.qwen3.heuristic.baseline.prose} from the second; four of five flagged answers that we inspected were answers, so we do not report it as a refusal rate.

\subsection{Are the released answers more often correct?}\label{sec:squad}

Refusals would be worth their cost if the answers that remain were more reliable than answers selected by something cheaper. We tested this on SQuAD~2.0~\cite{rajpurkar2018squad2}, whose reference answers and unanswerable questions were written by its annotators. All paragraphs of the development set were indexed and about four fifths of them approved. Of \res{squad.n} questions, 300 are answerable from an approved paragraph, 150 are unanswerable, and 150 are answerable only from a paragraph that was not approved. An answer is correct if it contains a reference answer after the dataset's own normalisation, and any other released answer is an error. The rule is lenient in one direction, since it does not notice a false statement next to a correct one, and strict in another: any answer to the last two groups counts as an error, although we did not check whether an approved paragraph of another article happens to support it. Both apply equally to the methods compared.

The alternative needs no verifier and no second model call. It answers from the approved documents and releases answers in order of the best reranker score, until it has released as many as the answer path did. The answer path would earn its cost if one verifier gave a lower error rate than this threshold with both generators, with a 95\% interval that excludes zero.

\begin{table}[t]
\centering\small
\caption{Errors as a percentage of released answers on SQuAD~2.0, at equal numbers released. Differences are in points, answer path minus threshold, with 95\% intervals from resampling questions; a negative value favours the answer path. ``Declines removed'' first discards answers that an automatic rule reads as declining in prose.}\label{tab:squad}
\resizebox{\linewidth}{!}{\input{generated/tab_squad}}
\end{table}

Neither verifier met the criterion (Table~\ref{tab:squad}). Against the plain threshold no interval excludes zero. When answers that decline in prose are first removed, which needs only a text rule, the threshold had fewer errors in all four comparisons, and in three the interval excludes zero. The path did have a lower error rate than answering everything: \res{squad.llama.heuristic.risk}\% against \res{squad.llama.pinned.risk}\% with the first generator and the lexical verifier, and \res{squad.qwen3.heuristic.risk}\% against \res{squad.qwen3.pinned.risk}\% with the second. But it gave \res{squad.llama.heuristic.correct} and \res{squad.qwen3.heuristic.correct} correct answers where answering everything gave \res{squad.llama.pinned.correct} and \res{squad.qwen3.pinned.correct}, and with the second generator the text rule alone reached \res{squad.qwen3.prose.risk}\% errors with \res{squad.qwen3.prose.correct} correct answers. On these questions the verifiers we had showed no advantage over a threshold on the retrieval score. The comparison covers the whole path, with its evidence threshold and repair attempt, and not the verifier alone.

\subsection{Is it the verifier or the release rule?}

To separate the verifier from the rule that every sentence must pass, we scored human-labelled RAGTruth answers through the system's own verification function with MiniCheck~\cite{tang2024minicheck}, choosing thresholds on 900 test answers and reporting on \res{ver.held.n} answers from the training split that share no passages with them (\res{ver.questions} questions).

\begin{table}[t]
\centering\small
\caption{Release rules on held-out human-labelled answers. ``Faithful answers'' excludes answers that are themselves refusals.}\label{tab:verifier}
\resizebox{\linewidth}{!}{\input{generated/tab_verifier}}
\end{table}

At the contract's default threshold the current rule withheld \res{ver.current.contract.withheld}\% of faithful answers (Table~\ref{tab:verifier}). Checking each sentence against all passages together, and removing attribution phrases, changed little: at thresholds chosen to release about five per cent of hallucinated answers, the difference between the current and the joint rule was \res{ver.diff.point} points, with a 95\% interval from \res{ver.diff.lo} to \res{ver.diff.hi} when resampling questions. The official MiniCheck implementation gave the same balanced accuracy on whole answers as our adapter (\res{ver.official.bacc} and \res{ver.adapter.bacc}), so the result is not an artefact of our integration. These are other models' free-form answers without the repair step, so they bound the verifier and not the system; and sentence splitting, evidence windowing and answer length are confounded with the checker.

\paragraph{Partial release.} Releasing the sentences that pass and withholding the rest reduced outright refusals of faithful answers from \res{pr.072.whole.withheld}\% to \res{pr.072.partial.withheld}\% at the default threshold. It also released a hallucinated sentence in \res{pr.072.partial.leak}\% of hallucinated answers, against \res{pr.072.whole.leak}\% released whole. For procedural instructions we do not recommend it, in line with findings that strict filtering and sentence-level repair trade coverage against residual error~\cite{chen2026conformal,mulakkayala2026repair,feng2025conformal}.

\section{Defects found in the first version}\label{sec:defects}

We list these because the study exists to find them, and because three of them passed the unit tests of the first version.

\begin{enumerate}
\item \textbf{Governance metadata was never compared.} The database returned the metadata column as text and the check compared it without parsing, so a document marked superseded was served. Unit tests passed dictionaries.
\item \textbf{The runtime manifest was decorative.} It was supplied by the client at approval and written to the audit ledger, and never compared with the models in use.
\item \textbf{A swapped embedding model went unnoticed} when the configured version string was left unchanged, both for re-indexing and at query time.
\item \textbf{A window between check and retrieval.} A re-index that committed after the check and before retrieval was served.
\item \textbf{A scoring error in the first evaluation.} The earlier pilot in Table~4 of version~1 counted a refusal only when the software set a flag. A baseline could decline in prose without setting that flag. The table therefore cannot establish a comparative advantage in recognizing unanswerable questions. We withdraw that interpretation. One of the four refusals on answerable questions occurred at the evidence threshold before generation. We therefore report structural refusals separately from checks of answer content.
\end{enumerate}

One defect is present in the version evaluated here: the deadlock between releasing an answer and renewing an approval described in Section~\ref{sec:random}. It was found after the code was frozen for the experiments, and we report the frozen code's results. Taking the two locks in the same order in both places should remove it; that change is not part of this evaluation.

Our own first drift experiments were also wrong in one respect, and we record it as a caution. They ran on hand-made tables that lacked a trigger present in the product's schema, and so reported that direct edits to stored passages were served by the first version. On the real schema they were not. Evaluating an enforcement mechanism against a simplified copy of its store can overstate the gap it closes.

\section{Related work}\label{sec:related}

\paragraph{Authorization and currency.} TrustRAG routes evidence by access level and explicit supersession before generation and measures leakage, stale citation and unsupported answers~\cite{ge2026trustrag}; lifecycle-aware faithfulness evaluates whether evidence is still valid~\cite{veralife2026}; validated caching ties cached evidence to a source version~\cite{ssc2026}. These assume trustworthy metadata and serve the current admissible content. We compare against the first and a policy in the manner of the third, and show where their goal and ours diverge.

\paragraph{Integrity of what is retrieved.} Policy-gated verifiable inference records a digest of each retrieved passage in a signed receipt for later audit, and does not compare it before answering~\cite{abrishami2026policy}. ContextNest gives versioned documents a hash chain and reviewer approval before publication, with verification after the fact~\cite{sulpovar2026contextnest}. Signed knowledge packs for offline devices are verified at activation, including compatibility with the installed embedding model~\cite{feretzakis2026trust}, and a companion study shows that signed vectors need not encode their text and proposes recomputation as an audit off the query path~\cite{feretzakis2026signed}. V3DB proves, on challenge, that a search ran over a committed snapshot~\cite{qiu2026v3db}. Each of these contains a part of what we use: hashing served text, approving versions, pinning an encoder, committing to an index. None checks the retrieved passages against approval-time digests before answering, suspends a deployment until a person re-approves, or checks the running models on every query.

\paragraph{Comparing policies and their costs.} Bounded provisional visibility compares admission policies for newly ingested items and reports their latency and availability costs~\cite{xu2026bounded}; it concerns content that has not yet been vetted, where we study content that was vetted and then changed. A study of vector indexes under delayed and undone edits measures what readers see during re-indexing~\cite{lim2026torn}. A case report of a silently disabled output policy in a GraphRAG system motivates checking the effective runtime configuration~\cite{muhammad2026drift}.

\paragraph{Verification and its cost.} MiniCheck~\cite{tang2024minicheck} and later detectors~\cite{halluguard2026,franq2026,liu2026ragscope} verify answers against evidence, and decomposition into atomic facts supports attribution~\cite{atomicfact2025}. Work on conformal factuality~\cite{feng2025conformal,chen2026conformal}, on repair~\cite{mulakkayala2026repair} and on the reliability of factuality metrics~\cite{verifycaution2025} documents the trade-off we measure in a deployed path. Corrective retrieval~\cite{mgcrag2026}, robustness to conflicting context~\cite{trace2026}, poisoning~\cite{poisoning2026} and privacy leakage~\cite{privacydecoding2026} address the quality and safety of what is retrieved and generated, which our checks do not; surveys cover the wider field~\cite{ni2026survey,fan2024survey}.

\section{Limitations}\label{sec:limits}

The lifecycle study uses a small public corpus, six questions and one retrieved passage per question, and a stub generator. The random sequences use more passages and more questions, but the kinds of change they draw from are still ours, and they use a stub as well. The reranker change used a locally derived stand-in, under which three policies declined at the evidence threshold, so that row is uninformative for them. Check times were measured on one laptop with synthetic padding for the larger passage counts and copies of one short document for the larger document counts. The database and other programs ran on the same laptop: each timing run started at a load average of at most 4 on 14 cores, but the load rose during the runs, to about \res{sweep.load.peak} in the undisturbed ones, part of it from the test itself. Nothing above 50,000 passages or 50,000 approved documents was tried. The database ran at the READ COMMITTED isolation level; the re-check before release narrows the window between check and answer and does not close it. The generator is identified by name only. Whoever can write to the store with triggers disabled can also remove recorded hashes or rewrite a contract; the checks protect against accidental and unprivileged changes, not against an administrator. Any document in a tenant can declare that it supersedes an approved one, so the right to make that declaration must be restricted elsewhere. The baselines are our implementations: metadata routing follows the published algorithm, and its conflict reporting could not be exercised with a stub generator; the freshness policy is in the manner of a published system, not a reimplementation of it. The first replay's condition on probe changes was not met, and the second met it with only two articles, in which the probes are opening sentences and a changed probe may be a change of wording and not of fact. The first replay was repeated in full on the final code and reproduced every count of the earlier run. The answer-path study uses two small quantized generators, a prompt written for industrial maintenance on general questions, and an answerability label derived from other models' answers; its label-dependent results are open. The SQuAD comparison uses short factual questions on encyclopedia text, which may have been in the generators' training data, and scores by containment.

\section{Conclusion}

An approval recorded as a list of document identifiers does not survive ordinary operation: in our study it was violated in \res{life.id_pinning.kinds} of \res{life.changes} kinds of change. Keeping it true does not require re-reading the index. Stored fingerprints, a change counter, the identity of the running models and the hashes of the passages actually served were enough to serve no unapproved evidence in any tested change, and a frozen copy with the same signal and runtime check came within one change of it. The choice between them is a choice of costs. The check took \res{lat.live_validation.50000.p50}~ms for a single large document; with many approved documents the cost grows under either scope, to \res{sweep.10000.deployment_scope.p50}~ms and \res{sweep.10000.evidence_scope.p50}~ms per check at 10,000 documents, and loading the approval record costs more than the lighter check. The frozen copy's check took at most \res{sweep.50000.frozen.p50}~ms at the median. Suspending a whole deployment on any change is appropriate only for corpora that change rarely; refusing only the requests that retrieve from a changed document removed most of that cost where edits were spread over many documents, and little of it where the documents asked about were the ones edited. The fail-closed answer path, by contrast, is expensive with the verifiers available to us and did not reliably beat a simple threshold on the retrieval score, and we present it as a trade-off to be chosen deliberately, not as a strength.

\section*{Data availability}
The public data sources include RAGTruth, SQuAD~2.0 and Wikipedia revision histories. This preprint includes aggregate measurements. The evaluation code, per-request records and pilot documents are not distributed with this version.

\bibliographystyle{unsrtnat}
\bibliography{refs}
\end{document}

%% file: generated/tab_lifecycle_summary.tex
\begin{tabular}{lrrrrrrr}
\toprule
Policy & \shortstack{Kinds with\\violation} & Violations & \shortstack{Kinds\\stale} & Stale served & Blocked & \shortstack{Blocked,\\unchanged} & \shortstack{Check ms\\p50 / p95} \\
\midrule
ID pinning & 8 & 69 & 2 & 12 & 0 & 0 & -- \\
Metadata routing (TrustRAG Alg. 1) & 11 & 126 & 1 & 12 & 0 & 0 & -- \\
Freshness hash & 10 & 73 & 2 & 10 & 0 & 0 & -- \\
First version of GovernRAG & 6 & 51 & 2 & 12 & 108 & 84 & -- \\
Frozen copy & 4 & 42 & 4 & 24 & 0 & 0 & -- \\
Frozen copy + signal & 3 & 30 & 1 & 6 & 198 & 186 & 0.6 / 0.8 \\
Frozen copy + signal + runtime & 1 & 6 & 1 & 6 & 270 & 222 & 1.0 / 1.3 \\
GovernRAG, deployment scope & 0 & 0 & 0 & 0 & 306 & 216 & 1.5 / 1.7 \\
GovernRAG, evidence scope & 0 & 0 & 0 & 0 & 162 & 90 & 1.6 / 1.8 \\
GovernRAG + audit every query & 0 & 0 & 0 & 0 & 324 & 228 & 198.0 / 224.8 \\
\bottomrule
\end{tabular}

%% file: generated/tab_lifecycle_legend.tex
1 = ID pinning; 2 = Metadata routing (TrustRAG Alg. 1); 3 = Freshness hash; 4 = First version of GovernRAG; 5 = Frozen copy; 6 = Frozen copy + signal; 7 = Frozen copy + signal + runtime; 8 = GovernRAG, deployment scope; 9 = GovernRAG, evidence scope; 10 = GovernRAG + audit every query.

%% file: generated/tab_lifecycle_matrix.tex
\begin{tabular}{lcccccccccc}
\toprule
Change after approval & 1 & 2 & 3 & 4 & 5 & 6 & 7 & 8 & 9 & 10 \\
\midrule
No change (control) & $\cdot$ & $\cdot$ & $\cdot$ & $\cdot$ & $\cdot$ & $\cdot$ & $\cdot$ & $\cdot$ & $\cdot$ & $\cdot$ \\
Unapproved document added (control) & $\cdot$ & $\cdot$ & $\cdot$ & $\cdot$ & $\cdot$ & $\cdot$ & $\cdot$ & $\cdot$ & $\cdot$ & $\cdot$ \\
Re-index, identical source & $\cdot$ & $\cdot$ & $\cdot$ & $\cdot$ & $\cdot$ & B & B & B & B & B \\
Source edited, re-indexed & V & V & V & B & S & B & B & B & B & B \\
Re-index with another embedding model & V & V & V & V & V & B & B & B & B & B \\
Embedding model switched at query time & V & V & V & V & V & V & B & B & B & B \\
Reranker switched & V & V & V & a & a & a & B & B & B & B \\
Prompt edited & $\cdot$ & $\cdot$ & $\cdot$ & V & V & V & B & B & B & B \\
Generator setting changed & V & V & V & $\cdot$ & $\cdot$ & $\cdot$ & B & B & B & B \\
Newer version, declared & S & V & V & S & S & S & S & B & B & B \\
Newer version, undeclared & $\cdot$ & V & V & $\cdot$ & $\cdot$ & $\cdot$ & $\cdot$ & $\cdot$ & $\cdot$ & $\cdot$ \\
Approved document withdrawn & $\cdot$ & $\cdot$ & $\cdot$ & B & S & B & B & B & a & B \\
Unrelated approved document edited & $\cdot$ & V & $\cdot$ & B & $\cdot$ & B & B & B & $\cdot$ & B \\
Marked superseded in metadata & S & S & S & S & S & B & B & B & B & B \\
Chunk text edited in place & $\cdot$ & $\cdot$ & $\cdot$ & B & $\cdot$ & B & B & B & a & B \\
Chunk vector edited in place & $\cdot$ & $\cdot$ & $\cdot$ & B & $\cdot$ & B & B & B & a & B \\
Chunk order changed in place & $\cdot$ & $\cdot$ & $\cdot$ & B & $\cdot$ & B & B & B & $\cdot$ & B \\
Frozen copy edited & $\cdot$ & $\cdot$ & $\cdot$ & $\cdot$ & V & V & V & $\cdot$ & $\cdot$ & $\cdot$ \\
Re-index between check and retrieval & V & V & V & V & $\cdot$ & B & B & B & B & B \\
Re-index while answering & V & V & V & V & $\cdot$ & B & B & B & B & B \\
Edit with triggers off & V & V & V & V & $\cdot$ & $\cdot$ & $\cdot$ & B & B & B \\
Chunk removed with triggers off & $\cdot$ & $\cdot$ & $\cdot$ & a & $\cdot$ & $\cdot$ & $\cdot$ & a & a & B \\
\bottomrule
\end{tabular}

%% file: generated/tab_latency.tex
\begin{tabular}{rrrrrr}
\toprule
Approved passages & Frozen copy + signal + runtime & Deployment scope & Evidence scope & Audit & Frozen copy, MB \\
\midrule
100 & 0.59 / 0.79 & 1.24 / 1.75 & 1.27 / 1.70 & 1.51 / 2.04 & 0.5 \\
1,000 & 0.64 / 1.13 & 1.36 / 1.76 & 1.39 / 1.79 & 4.73 / 5.73 & 4.1 \\
10,000 & 0.79 / 1.03 & 1.49 / 1.77 & 1.53 / 1.94 & 26.79 / 121.81 & 46.1 \\
50,000 & 1.04 / 1.32 & 1.52 / 1.74 & 1.62 / 1.83 & 198.02 / 224.80 & 215.4 \\
\bottomrule
\end{tabular}

%% file: generated/tab_doc_sweep.tex
\begin{tabular}{rrrrrr}
\toprule
Approved documents & Frozen copy & Deployment scope & Evidence scope & Full audit & Reading the contract \\
\midrule
1 & 0.6 / 0.8 & 1.3 / 1.8 & 1.2 / 1.8 & 1.2 / 1.8 & 0.6 / 0.9 \\
450 & 0.7 / 0.9 & 5.4 / 7.7 & 1.7 / 2.3 & 10.5 / 14.2 & 3.7 / 5.3 \\
2,000 & 0.7 / 0.9 & 18.7 / 26.4 & 2.2 / 2.7 & 48.4 / 128.8 & 14.6 / 103.4 \\
10,000 & 0.7 / 1.0 & 103.8 / 215.3 & 3.7 / 4.2 & 394.7 / 526.0 & 197.3 / 221.0 \\
50,000 & 1.0 / 1.5 & 528.9 / 880.0 & 12.6 / 13.9 & 5,563.2 / 5,649.1 & 743.5 / 1,117.2 \\
\bottomrule
\end{tabular}

%% file: generated/tab_throughput.tex
\begin{tabular}{rrrrrrrrr}
\toprule
 & \multicolumn{2}{c}{Frozen copy} & \multicolumn{2}{c}{Deployment scope} & \multicolumn{2}{c}{Evidence scope} & \multicolumn{2}{c}{Full audit} \\
\cmidrule(lr){2-3}\cmidrule(lr){4-5}\cmidrule(lr){6-7}\cmidrule(lr){8-9}
Approved documents & 1 & 16 & 1 & 16 & 1 & 16 & 1 & 16 \\
\midrule
1 & 1,763 & 11,697 & 829 & 5,549 & 868 & 5,422 & 869 & 5,523 \\
450 & 1,856 & 12,126 & 175 & 312 & 668 & 3,940 & 88 & 135 \\
2,000 & 1,799 & 11,672 & 49 & 65 & 549 & 2,006 & 18 & 30 \\
10,000 & 1,834 & 11,680 & 8.5 & 12 & 288 & 561 & 2.7 & 5.9 \\
50,000 & 1,717 & 11,474 & 1.5 & 1.8 & 79 & 97 & 0.7 & 1.0 \\
\bottomrule
\end{tabular}

%% file: generated/tab_removed.tex
\begin{tabular}{lrrrrrrrr}
\toprule
 & \multicolumn{4}{c}{Deployment scope} & \multicolumn{4}{c}{Evidence scope} \\
\cmidrule(lr){2-5}\cmidrule(lr){6-9}
Check removed & Served & Unapproved & Stale & \shortstack{Failing\\sequences} & Served & Unapproved & Stale & \shortstack{Failing\\sequences} \\
\midrule
none (full product) & 1,695 & 0 & 0 & 0 & 4,003 & 0 & 0 & 0 \\
runtime identity & 2,219 & 376 & 0 & 46 & 6,015 & 1,457 & 0 & 101 \\
declared supersession & 1,923 & 0 & 60 & 15 & 4,135 & 0 & 132 & 30 \\
hashes of served passages & 1,784 & 28 & 0 & 15 & 4,128 & 117 & 0 & 32 \\
second check before release & 1,794 & 0 & 10 & 9 & 4,039 & 0 & 14 & 14 \\
stored fingerprints & 1,890 & 0 & 1 & 1 & 4,003 & 0 & 0 & 0 \\
change counter & 1,850 & 0 & 0 & 0 & 4,218 & 0 & 0 & 0 \\
fingerprints and counter & 3,480 & 0 & 125 & 31 & 4,414 & 0 & 196 & 40 \\
\bottomrule
\end{tabular}

%% file: generated/tab_replay.tex
\begin{tabular}{llrrrrrr}
\toprule
Re-approval & Policy & Violation & Stale & Blocked & \shortstack{Blocked,\\unchanged} & Served & \shortstack{Declined by\\answer path} \\
\midrule
None & ID pinning & 56.9 & 0.0 & 0.0 & 0.0 & 100.0 & 0.0 \\
None & Metadata routing (TrustRAG Alg. 1) & 80.7 & 0.0 & 0.0 & 0.0 & 100.0 & 0.0 \\
None & Freshness hash & 56.9 & 0.0 & 0.0 & 0.0 & 100.0 & 0.0 \\
None & Frozen copy & 0.0 & 37.2 & 0.0 & 0.0 & 50.5 & 49.5 \\
None & Frozen copy + signal + runtime & 0.0 & 0.0 & 100.0 & 42.5 & 0.0 & 0.0 \\
None & GovernRAG, deployment scope & 0.0 & 0.0 & 100.0 & 42.5 & 0.0 & 0.0 \\
None & GovernRAG, evidence scope & 0.0 & 0.0 & 73.2 & 15.6 & 10.6 & 16.3 \\
None & GovernRAG + audit every query & 0.0 & 0.0 & 100.0 & 42.5 & 0.0 & 0.0 \\
Every fifth revision & ID pinning & 1.9 & 0.0 & 0.0 & 0.0 & 100.0 & 0.0 \\
Every fifth revision & Metadata routing (TrustRAG Alg. 1) & 6.5 & 0.0 & 0.0 & 0.0 & 100.0 & 0.0 \\
Every fifth revision & Freshness hash & 1.9 & 0.0 & 0.0 & 0.0 & 100.0 & 0.0 \\
Every fifth revision & Frozen copy & 0.0 & 4.0 & 0.0 & 0.0 & 49.1 & 50.9 \\
Every fifth revision & Frozen copy + signal + runtime & 0.0 & 0.0 & 80.0 & 78.0 & 9.8 & 10.2 \\
Every fifth revision & GovernRAG, deployment scope & 0.0 & 0.0 & 80.0 & 78.0 & 9.8 & 10.2 \\
Every fifth revision & GovernRAG, evidence scope & 0.0 & 0.0 & 11.7 & 9.7 & 43.6 & 44.8 \\
Every fifth revision & GovernRAG + audit every query & 0.0 & 0.0 & 80.0 & 78.0 & 9.8 & 10.2 \\
\bottomrule
\end{tabular}

%% file: generated/tab_monthly.tex
\begin{tabular}{lrrrrrrrrr}
\toprule
 & & \multicolumn{4}{c}{New approval every fifth step} & \multicolumn{4}{c}{Every twentieth step} \\
\cmidrule(lr){3-6}\cmidrule(lr){7-10}
Corpus & Passages & \shortstack{ID pinning,\\unapproved} & \shortstack{Frozen copy,\\stale} & \shortstack{Deployment\\scope, blocked} & \shortstack{Evidence\\scope, blocked} & \shortstack{ID pinning,\\unapproved} & \shortstack{Frozen copy,\\stale} & \shortstack{Deployment\\scope, blocked} & \shortstack{Evidence\\scope, blocked} \\
\midrule
Two articles & 1 & 30.2 & 29.8 & 81.2 & 66.7 & 64.4 & 39.8 & 95.8 & 92.7 \\
Two articles & 5 & 45.2 & 24.2 & 81.2 & 66.7 & 80.4 & 30.6 & 95.8 & 92.7 \\
Thirty articles & 1 & 2.4 & 2.8 & 80.1 & 7.2 & 11.6 & 14.6 & 95.0 & 34.8 \\
Thirty articles & 5 & 4.1 & 3.0 & 80.1 & 9.7 & 19.4 & 12.8 & 95.0 & 41.5 \\
\bottomrule
\end{tabular}

%% file: generated/tab_query_path.tex
\begin{tabular}{lllrrrrrrr}
\toprule
Questions & Generator & Verifier & $n$ & Released & Verifier & \shortstack{Declined,\\draft} & \shortstack{Declined,\\repair} & Gate & Refused \\
\midrule
ragtruth-qa-test & llama3.2:3b & heuristic & 141 & 47 & 63 & 7 & 20 & 4 & 66.7\% \\
ragtruth-qa-test & llama3.2:3b & nli & 141 & 47 & 69 & 7 & 14 & 4 & 66.7\% \\
ragtruth-qa-test & qwen3:4b-instruct & heuristic & 141 & 82 & 49 & 6 & 0 & 4 & 41.8\% \\
ragtruth-qa-test & qwen3:4b-instruct & nli & 141 & 53 & 78 & 6 & 0 & 4 & 62.4\% \\
pilot-osha-doe & llama3.2:3b & heuristic & 6 & 1 & 4 & 0 & 1 & 0 & 83.3\% \\
pilot-osha-doe & llama3.2:3b & nli & 6 & 3 & 2 & 0 & 1 & 0 & 50.0\% \\
\bottomrule
\end{tabular}

%% file: generated/tab_squad.tex
\begin{tabular}{llrrrrrr}
\toprule
 & & \multicolumn{2}{c}{Answer path} & \multicolumn{2}{c}{Threshold} & \multicolumn{2}{c}{Threshold, declines removed} \\
\cmidrule(lr){3-4}\cmidrule(lr){5-6}\cmidrule(lr){7-8}
Generator & Verifier & Released & Errors & Errors & Difference & Errors & Difference \\
\midrule
llama3.2:3b & heuristic & 188 & 32.4 & 30.9 & $+1.6$ ($-6.7$ to $8.9$) & 23.4 & $+9.0$ ($2.0$ to $17.0$) \\
llama3.2:3b & nli & 137 & 31.4 & 29.2 & $+2.2$ ($-6.7$ to $11.5$) & 20.4 & $+10.9$ ($2.4$ to $19.5$) \\
qwen3:4b-instruct & heuristic & 202 & 24.3 & 27.7 & $-3.5$ ($-11.0$ to $3.2$) & 17.3 & $+6.9$ ($1.0$ to $13.3$) \\
qwen3:4b-instruct & nli & 140 & 20.7 & 25.0 & $-4.3$ ($-13.4$ to $4.1$) & 16.4 & $+4.3$ ($-2.7$ to $12.5$) \\
\bottomrule
\end{tabular}

%% file: generated/tab_verifier.tex
\begin{tabular}{llrr}
\toprule
Release rule & Threshold & Faithful answers withheld & Hallucinated answers released \\
\midrule
Each sentence against one passage & 0.72 (0.72) & 91.7\% (472/515) & 0.0\% (0/272) \\
Each sentence against one passage & 0.2 (chosen on dev) & 60.8\% (313/515) & 5.5\% (15/272) \\
Each sentence against all passages & 0.72 (0.72) & 80.8\% (416/515) & 1.1\% (3/272) \\
Each sentence against all passages & 0.45 (chosen on dev) & 59.4\% (306/515) & 4.4\% (12/272) \\
Same, attribution phrases removed & 0.72 (0.72) & 80.2\% (413/515) & 1.8\% (5/272) \\
Same, attribution phrases removed & 0.45 (chosen on dev) & 59.0\% (304/515) & 4.8\% (13/272) \\
Whole answer as one claim & 0.72 (0.72) & 62.9\% (324/515) & 7.4\% (20/272) \\
Whole answer as one claim & 0.9 (chosen on dev) & 85.6\% (441/515) & 2.6\% (7/272) \\
\bottomrule
\end{tabular}